\documentclass[
preprint,
 amsmath,amssymb,
 aps,
]{revtex4-2}

\usepackage{graphicx}
\usepackage{dcolumn}
\usepackage{bm}
\usepackage[dvipsnames]{xcolor}

\usepackage{hyperref}

\usepackage[capitalize]{cleveref}

\begin{document}


\title{Competing instabilities and state selection in two-dimensional, non-variationally coupled Swift-Hohenberg equations}

\author{Emil Stråka}
\affiliation{%
 Department of Chemistry and Materials Science \& Center of Excellence in Life-Inspired Hybrid Materials LIBER, \\ Aalto University
 \\P.O. Box 16100 Aalto, Espoo 00076, Finland
}%


\author{Max Philipp Holl}
\affiliation{%
 Department of Chemistry and Materials Science \& Center of Excellence in Life-Inspired Hybrid Materials LIBER, \\ Aalto University
 \\P.O. Box 16100 Aalto, Espoo 00076, Finland
}%
\author{Maria Sammalkorpi}
\affiliation{%
 Department of Chemistry and Materials Science \& Center of Excellence in Life-Inspired Hybrid Materials LIBER, \\ Aalto University
 \\P.O. Box 16100 Aalto, Espoo 00076, Finland
}%

\author{Mikko P. Haataja}
\affiliation{%
 Department of Mechanical and Aerospace Engineering \& Princeton Materials Institute \& Omenn-Darling Bioengineering Institute
\\ Princeton University
\\ Princeton, NJ 08544, USA}%


\date{\today}

\begin{abstract}
{{We investigate pattern selection and dynamics in two non-variationally coupled generalized Swift–Hohenberg equations in two spatial dimensions. Each uncoupled equation favors a different pattern geometry. Linear stability analysis identifies stationary and oscillatory instabilities and their dependence on coupling strength and preferred wavelength. Weakly nonlinear analysis predicts the stability of rolls, squares, and hexagons near stationary instability thresholds, while a single-mode approximation yields a criterion for the onset of translation. Direct numerical simulations support the analytical predictions within their applicable regimes and reveal additional behavior, including localized activity and persistent irregular peak merging and splitting. These dynamics resemble features reported in electroferrofluid experiments and motivate further investigation of competing instabilities in a broader class of driven complex fluids.}}

\end{abstract}

\maketitle

\section{\label{sect:intro} Introduction}

Pattern formation is ubiquitous in nature occurring in a diverse range of systems and length scales, from atomistic scale quantum mechanical Bose-Einstein condensates \cite{zhang2020pattern,steinberg2022exploring,steinberg2024localized}, to the large scale structure of the universe \cite{sornborger1999patterns,sornborger2000pattern,newell2019pattern}. Many of the fundamental principles underlying pattern formation are universal across the different systems, regardless of their components or microscopic details \cite{RevModPhys.65.851}. Complex fluids comprise a particularly intriguing example of such pattern forming systems \cite{ewoldt2022designing,chen2010rheology, zia2018active}. They are fluids whose time-dependent microstructure influences the macroscopic dynamics of the fluid, which in turn back-react on the microstructure. The additional degrees of freedom that result from the microstructure of the complex fluid result in such fluids exhibiting a richer spectrum of dynamic behaviors and instability phenomena than those observed in simple fluids, such as domains in phase-separated mixtures, layers in liquid crystals, and periodic domains in block-copolymer systems \cite{wu2007density,lodge2022dynamics,tanaka2012viscoelastic}.   

Another type of patterning response in a complex fluid is that which arises from the presence of an applied field. A particularly intriguing example of such systems is a {\it{ferrofluid}}, in which the presence of a stable suspensions of ferromagnetic nanoparticles endow the fluid with (super)paramagnetic properties~\cite{rosensweig2013ferrohydrodynamics, odenbach2008ferrofluids,shliomis1974magnetic}.  In such systems, when a magnetic field is applied normal to an interface between the ferrofluid and a non-magnetic fluid, the interface may undergo a so-called Rosensweig instability, leading to a stationary periodic pattern whose symmetry, wavelength and amplitude can be predicted upon minimizing an appropriate free energy \cite{cowley_rosensweig_1967, rosensweig2013ferrohydrodynamics, gailītis_1977}. Other examples of {\it{non-equilibrium}}, driven pattern formation include the Rayleigh-Bénard instability in which a fluid heated from below results in the onset of hydrodynamic convection \cite{benard1900etude, rayleigh1916lix,chandrasekhar2013hydrodynamic}.

Interestingly, recent experimental studies in non-equilibrium, charged ferrofluid systems, so-called {\it{electroferrofluids}}, revealed unique patterning under combined external electric and magnetic fields, namely the presence of irregular and persistent spatio-temporal dynamics of the Rosensweig-like patterns \cite{EFF, doi:10.1126/sciadv.abi8990}. It was hypothesized that the time-evolution resulted from the interaction of two competing instabilities, a Rosensweig-like instability induced by the magnetic field and a convective instability induced by the electric field.  
Similar pattern competition occurs in a ferrofluid heated from below, making it susceptible to both Rosensweig and Rayleigh-Bénard type instabilities. Such a system was in fact studied theoretically utilizing linear stability analysis in Ref.~\cite{weilepp1996competition}. However, the authors did not further pursue examining the patterning response in the non-linear regime, neither theoretically nor experimentally.

Motivated by these findings on pattern competition and the related instabilities, we examine here the spatio-temporal dynamics and pattern formation behavior for  two competing instabilities using a simplified model consisting of two non-variationally coupled generalized Swift-Hohenberg (gSH) equations in two spatial dimensions (2D). The gSH equation was chosen for the study because it is a minimal model equation for Type 1 instabilities, such as the Rosensweig or Rayleigh-Bénard ones, as per the classification scheme of Cross and Hohenberg \cite{RevModPhys.65.851}. Notably, similar models have previously only been studied mainly in 1D, and limited to the basic Swift-Hohenberg (SH) equation \cite{schuler2014spatio,localcontrol,tateyama2024pattern, tateyama2026higher}. More general 1D cases featuring both linearly and non-linearly coupled SH equations have also been investigated \cite{frohoff2023stationary}.  

In the prior 1D studies, Schuler \textit{et al}.~investigated the linear stability behavior of two non-variationally coupled SH equations showcasing the existence of both Turing and oscillatory instabilities \cite{schuler2014spatio}. They further probed the patterning using direct numerical integration which revealed static Turing patterns, traveling waves, their coexistence, as well as chaotic patterns \cite{schuler2014spatio}. 
Based on the same model, Becker \textit{et al.}~demonstrated the coexistence of Turing and oscillatory patterns both numerically and analytically at the weakly non-linear level via an amplitude equation approach, and identified the controlling mechanism for the interplay between the coexisting patterns \cite{localcontrol}. 
Tateyama \textit{et al}.~in turn considered both variational and non-variational couplings in 1D \cite{tateyama2024pattern}, and probed the resulting pattern formation behavior in detail using both analytical and numerical methods. In particular, they observed the existence of Turing patterns, traveling wave patterns and more complex variable amplitude patterns \cite{tateyama2024pattern}. In further work, Tateyama \textit{et al}.~expanded their analysis of the same set of equations, further unveiling the bifurcation structure of the coupled 1D-system~\cite{tateyama2026higher}. Finally, Frohoff-Hülsmann \textit{et al}.~studied the existence of steady asymmetric states in several different continuum models which included a non-linearly coupled gSH-type system \cite{frohoff2023stationary}.

We extend the investigation of the two-dimensional model introduced in Ref.~\cite{EFF} which consists of two non-variationally coupled gSH equations with nonlinear terms that support different pattern geometries. Intriguingly, Ref.~\cite{EFF} reported persistent spatiotemporal dynamics for a particular choice of coupling strengths, resembling the “active Rosensweig” patterns observed in an electroferrofluid. Here, we examine how coupling strength and preferred wavelength affect pattern selection and dynamics over a broader parameter range. Linear and weakly nonlinear analyses identify instability and pattern-selection regimes, while a single-mode approximation provides a criterion for the onset of translation. Direct numerical simulations both validate these predictions and reveal irregular dynamics not captured by our analytical approaches.

\begin{figure}[t!]
\centering
\includegraphics[width=1\linewidth]{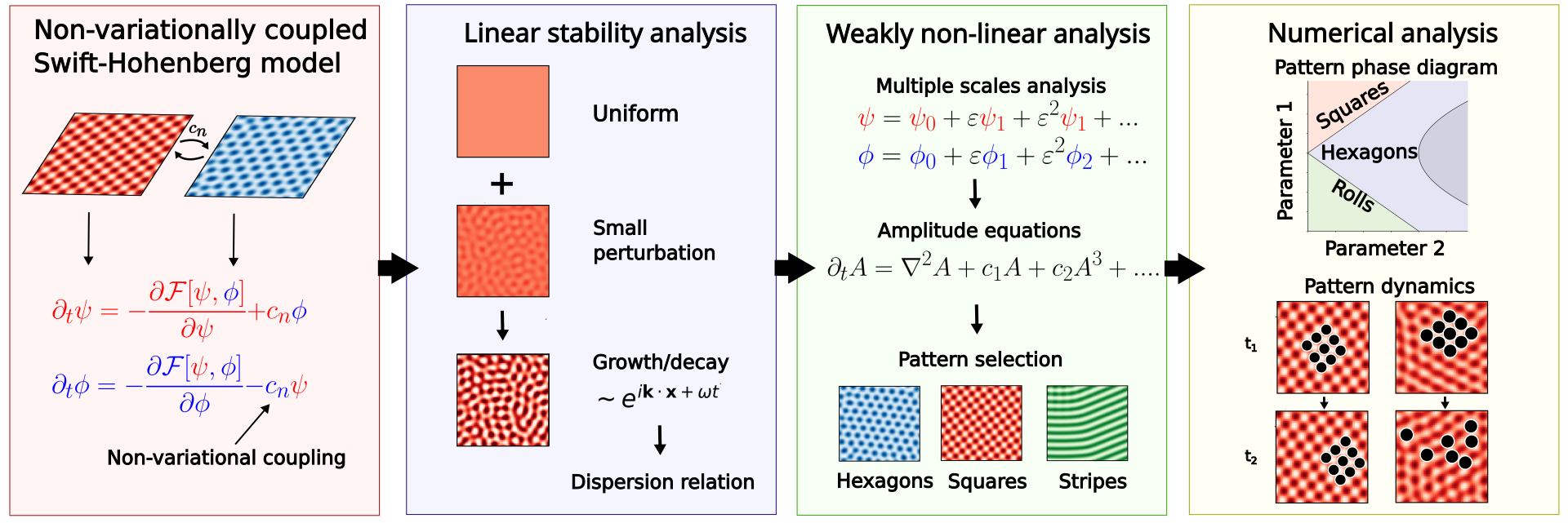}
\caption{\label{fig:fig1} {{
Schematic overview  of the  manuscript. Section \ref{sect:model} introduces  the coupled gSH model, while Section \ref{sect:linstab} analyzes the stability of the homogeneous state and identifies its instabilities. Section \ref{sect:wna} in turn uses weakly nonlinear analysis to assess the pattern stability and a single-mode approximation to predict the onset of translation. Finally, Section \ref{sect:numerics} examines pattern formation and dynamics through direct numerical simulations. }}
}
\end{figure}

The paper is organized as follows (see also Fig.~\ref{fig:fig1}). Section \ref{sect:model}  introduces the model, while Section \ref{sect:linstab} analyzes the linear stability of the homogeneous state. Section \ref{sect:wna} in turn presents the weakly nonlinear and single-mode analyses. Numerical results are reported in Section \ref{sect:numerics}, while a discussion of the key results and concluding remarks can be found in Sections \ref{sect:disc} and \ref{sect:concl}, respectively.

\section{Model}\label{sect:model}
Let us consider two real 2D time-dependent scalar fields $\psi\left(x,y,t\right)$ and $\phi\left(x,y,t\right)$ governed by the coupled gSH equations 
\begin{equation}\label{eq:SH_1}
    \partial_t \psi = [\epsilon_1 - (q_1^2 + \nabla^2)^2]\psi + \alpha_1\psi^2  - \beta_1\psi^3 - \gamma_1\psi\Delta^2\psi^2 + (c_\mathrm{v} +c_\mathrm{n})\phi
\end{equation}
and
\begin{equation}\label{eq:SH_2}
\partial_t \phi = [\epsilon_2 - (q_2^2 + \nabla^2)^2]\phi + \alpha_2\phi^2  - \beta_2\phi^3 - \gamma_2\phi\Delta^2\phi^2 + (c_\mathrm{v} - c_\mathrm{n})\psi.
\end{equation}
For an uncoupled gSH equation, $\epsilon_i$ is the control parameter, $q_i$ fixes the inverse length scale of the characteristic pattern, $\alpha_i$ and $\beta_i$ are the coefficients for the quadratic and the cubic terms while $\gamma_i$ is the coefficient for the higher order derivative term. The quadratic terms break the $\psi \Leftrightarrow -\psi$ [$\phi \Leftrightarrow -\phi$] symmetry, thus facilitating the formation of hexagonal patterns, while the higher order derivative terms are needed for the stabilization of square patterns \cite{PhysRevE.54.1560, bestehorn1984transient,bestehorn1992study,herrero1994stability}. Previously, this form has  been used to study fronts between squares and hexagons, and also the competition between square and roll forming instabilities \cite{PhysRevE.54.1560,EFF}. It is worth noting that squares can be stable only if $\beta_{1,2}<0$~\cite{PhysRevE.54.1560, herrero1994stability}; however, for $\beta<0$, the free energy does not have a global minimum, as the free energy of the constant amplitude solution diverges to $-\infty$. Thus, any stable patterned state corresponds to a local, rather than global minimum of the free energy. Finally, the two gSH equations are  coupled via the variational and non-variational couplings $c_\mathrm{v}$ and $c_\mathrm{n}$, respectively. It should be noted that the choices $c_\mathrm{n}=\pm c_\mathrm{v}$ represent special cases in which one of the fields completely decouples from the other, and as such are not of particular interest in the present work.

\section{Linear stability analysis}
\label{sect:linstab} 
As a first step towards developing a quantitative understanding of the emergence of instabilities and stable patterns in the coupled gSH system from \cref{eq:SH_1} and \cref{eq:SH_2}, we carry out a linear stability analysis of the homogeneous state $ \boldsymbol{\Psi}=\left[\psi,\phi\right]^\mathrm{T}=\left[0,0\right]^\mathrm{T}$ (see \cref{sect:AppendixLinStab} for details). To this end, we assume a perturbation of the form 
$
    \boldsymbol{\Psi}=\boldsymbol{\Psi}'=  \left[\psi',\phi'\right]^T A_0e^{i kx+\omega t}
$
where $A_0$ denotes the amplitude, $k$ the wavenumber, and $\omega$ the frequency of the perturbation. The coupled system of equations, \cref{eq:SH_1} and \cref{eq:SH_2}, is solved using this ansatz to linear order in the perturbation amplitude $A_0$, which yields the dispersion relation $\omega(k)$. Instability onset occurs when the largest real part of $\omega(k)$ is zero, \textit{i.e.}, $\max (\text{Re}(\omega))=0$. If the corresponding $\text{Im}(\omega)=0$ and $k\neq 0$, the instability onset is that of a static (or Turing) type, while $\text{Im}(\omega)\neq0$ and $k\neq 0$ signifies an oscillatory (in time) instability, also known as a wave instability.  Hence, the linear stability analysis will reveal both static Turing and oscillatory wave instabilities, as well as possible regions of coexistence between the two, in line with prior studies of non-variationally coupled SH equations \cite{localcontrol,schuler2014spatio,tateyama2024pattern, tateyama2026higher}.

For our coupled gSH model, the dispersion contains both fast and slow modes, which read
\begin{equation}\label{eq:disp_rel}
    \omega_\pm\left(k\right)=\frac{f_1(k)+f_2(k)}{2}\pm \sqrt{\left(\frac{f_1(k)-f_2(k)}{2}\right)^2-  \left(c_\mathrm{n}^2-c_\mathrm{v}^2\right)},
\end{equation}
where the index $\pm$ indicates the sign of the square root term, and $f_i\equiv \epsilon_i-(q_i^2-k^2)^2$ for $i \in \left\{ 1,2\right\}$.  We consider the wavenumber, both the variational and non-variational couplings, $c_\mathrm{v}$ and $c_\mathrm{n}$, as well as the characteristic inverse length scale of the $\phi$ field, $q_2$, as variables in our analysis. Without any loss of generality, the characteristic (inverse) length scale of the $\psi$ field is kept fixed, \textit{i.e.}, $q_1 = 1$. Furthermore, since we are always free to choose the length scale of the field with the larger intrinsic length scale as reference, we will restrict our analysis to $q_2\geq 1$ without loss of generality.

\begin{figure}[t!]
\centering
\includegraphics[width=0.75\linewidth]{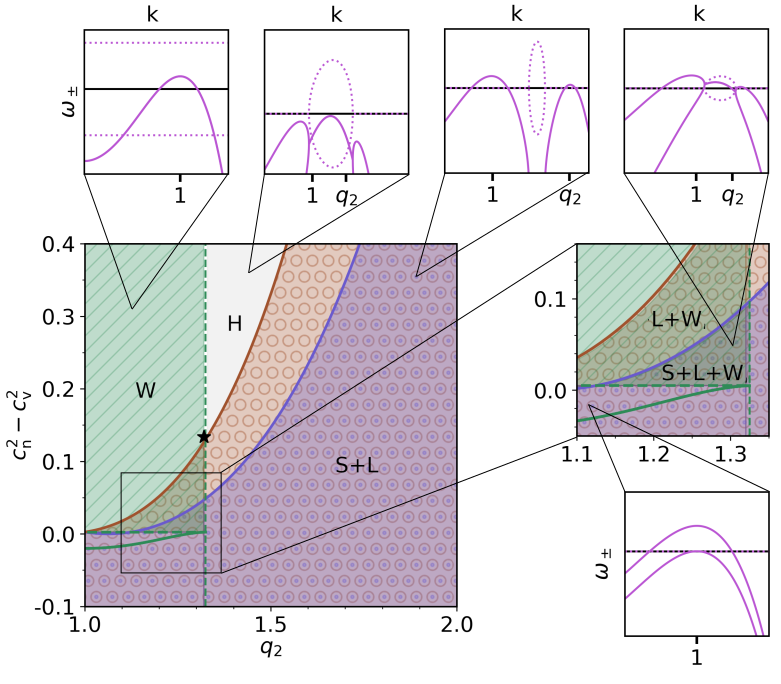}
\caption{\label{fig:fig2} {{
Linear stability diagram of the homogeneous state of \cref{eq:SH_1,eq:SH_2} as a function of the coupling combination  $c_\mathrm{n}^2-c_\mathrm{v}^2$ and  and the characteristic inverse length scale $q_2$ of the uncoupled $\phi$-field. Gray indicates stability of the homogeneous (H) state. 
Blue and red denote stationary instabilities at short (S) and long (L) wavelengths, respectively. Green denotes an oscillatory wave (W) instability. Overlapping regions indicate simultaneous linear instabilities. 
Insets show representative dispersion relations $\omega_\pm$ from \cref{eq:disp_rel}: pink and green curves correspond to $\omega_+$ and $\omega_-$, respectively, with solid (dotted) lines indicating real (imaginary) parts. The star marks the co-dimension 2 point, where the  stationary and oscillatory instability conditions are simultaneously satisfied.}}
}
\end{figure}

A few additional general comments are in order. First, we note that in the absence of a non-variational coupling ($c_\mathrm{n}=0$), $\omega_\pm$ are purely real as expected, implying that only Turing-like instabilities are present. Second, in the absence of a variational coupling ($c_\mathrm{v}=0$), sufficiently large values of $c_\mathrm{n}$ lead to complex valued $\omega_\pm$, promoting emergence of oscillatory instabilities.  
Representative plots of \cref{eq:disp_rel} for different parameter regimes are shown in \cref{fig:fig2} where we have fixed $\epsilon_1=2 \epsilon_2=0.2$; for this choice, when the fields are uncoupled, both $\psi$ and $\phi$ feature Turing instabilities with pattern length scales $2 \pi$ and $2\pi/q_2$, respectively.

Now, inspection of \cref{eq:disp_rel} reveals that that oscillatory wave instabilities (green region in \cref{fig:fig2}) occur when the argument of the square root becomes negative. For the critical oscillatory, or wave, wavenumber $k_\mathrm{W}$ this corresponds to the variables $\mathrm{c_v}$, $\mathrm{c_n}$, and $q_2$ attaining values delineated by
\begin{equation}\label{eq:q2w}
    1 \leq q_2 <\sqrt{1+\sqrt{2\left(\epsilon_{2}+\epsilon_1\right)}}
\end{equation}
and
\begin{equation}
    c_\mathrm{n}^2-c_\mathrm{v}^2>\frac{1}{4}\left(\epsilon_1-\epsilon_2\right)^2.
\end{equation}
 Therefore, once the control parameters for the individual fields, \textit{i.e.}, $\epsilon_1$ and $\epsilon_2$, and field couplings have been fixed, oscillatory instabilities can only exist over a limited range of length scale separations. Furthermore, the marginal stability lines, defined by $\text{Re}(\omega)=0$, which correspond to the onset of a static Turing instability are obtained by setting $\omega_{-}(k)=0$ which can be solved in terms of the couplings to yield
$
    c_\mathrm{n}^2-c_\mathrm{v}^2= -f_1 \left(k_i \right) f_2 \left(k_i \right)
$
where the indices $i \in \left\{\mathrm{S,L}\right\}$ indicate short and long wavelength instabilities respectively.

Notably, the wave (W) instability arises at wavenumber $k_\mathrm{W}$ at a value intermediate between the short and long wavelength instabilities $k_\mathrm{S}$ and $k_\mathrm{L}$. This allows plotting a ``marginal stability curve'' for $k_\mathrm{W}$ shown as the solid green line in \cref{fig:fig2}. This curve is, however, not a proper marginal stability curve, as in this region a positive eigenvalue always exists. Instead, the curve indicates the point at which the second eigenvalue of the dispersion becomes positive. The case $q_2=1=q_1$ is special as in this limit, the critical wavenumber for the oscillatory and static instabilities are the same, corresponding to $k=1$, as the two coupled equations share the same intrinsic length scale.  

For values of $q_2$ defined by \cref{eq:q2w}, a positive eigenvalue always exists. This implies that the homogeneous state is always unstable and experiences either a static or an oscillatory instability. [Of course, due to the non-zero driving, the homogeneous state of the fields is always unstable in the absence of couplings.] 
Outside the interval defined by \cref{eq:q2w}, on the other hand, the homogeneous state is either stable or has a stationary instability. 

The oscillatory instability parameter range, \cref{eq:q2w}, increases relatively slowly in range as a function of $\epsilon_1 + \epsilon_2$; in fact, it can be readily deduced that $q_2\sim (\epsilon_1+\epsilon_2)^{1/4}$ for large $\epsilon_1,\epsilon_2$ (see also the shaded green region in \cref{fig:fig2}). 
This means that the fields must experience very large driving forces for a wave instability to form if the characteristic length scales of the fields differ significantly.

Furthermore, \cref{fig:fig2} shows a region where the system displays simultaneously both static and oscillatory instabilities. This takes place in the parameter ranges delineated by $1 \leq q_2 <\sqrt{1+\sqrt{2\left(\epsilon_{2}+\epsilon_1\right)}}$ and $\frac{1}{4}\left(\epsilon_1-\epsilon_2\right)^2<c_\mathrm{n}^2-c_\mathrm{v}^2< -f_1 \left(k_i \right) f_2 \left(k_i \right),\:\:\: i \in \left\{\mathrm{S,L}\right\}$. Previous studies utilizing weakly non-linear analysis have shown that in 1D that there exists regions of bistability and coexistence between Turing and wave instabilities~\cite{localcontrol}. The same is expected to hold true also in 2D but the study of this is left for future work. The onset point at which this  simultaneous Turing and oscillatory instability takes place coincides with the co-dimension 2 (CD2) point, \textit{i.e}, the point where the two independent bifurcation conditions are simultaneously satisfied. This occurs at $q_{2,\mathrm{CD2}}=\sqrt{1+\sqrt{2\left(\epsilon_{2}+\epsilon_1\right)}}$ and $c_\mathrm{n}^2-c_\mathrm{v}^2=-f_1 \left(k_{\rm{L}} \right)f_2 \left(k_{\rm{L}} \right)$. The CD2 point is marked by a star in \cref{fig:fig2}.

To briefly summarize the key results and observations thus far, we note that the linear stability analysis for the coupled gSH \cref{eq:SH_1,eq:SH_2} in terms of the couplings, $c_\mathrm{n}$ and $c_\mathrm{v}$, as well as the length scale of the uncoupled $\phi$-field $q_2$, revealed the existence of both stationary Turing and oscillatory (wave) instabilities. The oscillatory instability emerged due to the non-variational coupling $c_\mathrm{n}$ which induces chase-and-run type dynamics for the two fields; for the set of parameters employed here, the characteristic length scales of the two coupled fields must be of similar order.

\section{Weakly non-linear analysis}\label{sect:wna} 
While linear stability analysis yields important insights into the emergence of static or oscillatory instabilities, evolution of the instabilities beyond their onset cannot be captured with this approach. To remedy this, we now extend our analysis to the weakly nonlinear regime.

\subsection{Amplitude equation analysis}
We employ the standard approach of multiple scales expansions, enabling the derivation of the so-called amplitude equations~\cite{RevModPhys.65.851, herrero1994stability}. In multiple-scales analysis, a small parameter $\varepsilon$ marking the distance from onset of the instability is introduced after which $\boldsymbol{\Psi}$ is expanded as a power series in $\epsilon^p$, where $p$ is a model-dependent power. Here we set $p=1/2$, which results in all linear and non-linear terms appearing in the expansion at their lowest non-trivial order \cite{RevModPhys.65.851}. This leads to an expansion of $\boldsymbol{\Psi}$ with respect to $\varepsilon^{1/2}$:
\begin{equation}\label{eq:eps_expansion}
    \boldsymbol{\Psi}=\boldsymbol{\Psi}_0+\varepsilon^{1/2} \boldsymbol{\Psi}_1+\varepsilon \boldsymbol{\Psi}_2+...
\end{equation}
where $\boldsymbol{\Psi}_n$ has the general form
\begin{equation}\label{eq:expansion}
    \boldsymbol{\Psi}_n = \sum_{j=1}^6  \left[R_{j,n} \binom{\psi_{j,n}}{\phi_{j,n}}+A_{j,n} \binom{\psi_{j,n}}{\phi_{j,n}}e^{i\mathbf{k_{\rm{j}} \cdot r}}+{\rm{c.c.}} \right] +\sum^{12}_{m=7} \left[B_{m,n} \binom{\psi_{m,n}}{\phi_{m,n}}e^{i\mathbf{k_{\rm{m}} \cdot r}}+{\rm{c.c.}} \right].   
\end{equation}
Here, $\mathbf{r}$ denotes the position vector, $\psi_{j,n}$ and $\phi_{j,n}$ are the eigenvectors at order $n$ for the wave vector $\mathbf{k}_j$, while the amplitudes $A_{j,n}=A_{j,n}(X,Y,T)$ are functions of the ``slow'' variables $T\equiv \varepsilon t$, $X \equiv \varepsilon^{1/2}x$ and $Y \equiv  \varepsilon^{1/4} y$. The $R_{j,n}$ terms are independent of the fast scales $x$, $y$, and $t$, while the terms with amplitudes $B_{m,n}$ are of order $\mathcal{O}\left( A_{j,n}^{2}\right)$ or higher; they correspond to higher order harmonics needed to derive the amplitude equations in a consistent manner. Here we will only be focusing on pattern selection, so in the proceeding section we will not aim to construct the individual field amplitudes defined by \cref{eq:expansion}, rather we will obtain the equations of motion for the shared amplitudes $R_{j,n}$ $A_ {j,n}$, and $B_{m,n}$.

The wave vectors $\mathbf{k}_j$, $j\in \left\{1,2,3,4,5,6\right\}$, all satisfy $\left|\mathbf{k}_j\right|=k_\mathrm{c}$ and their directions are chosen so as to accommodate roll, square and hexagonal patterns \cite{PhysRevE.54.1560}. The wave vectors $\mathbf{k}_m, m\in \left\{7,8,9,10,11,12\right\}$ in turn are linear combinations of the wave vectors $\mathbf{k}_j$, $j\in \left\{1,2,3,4,5,6\right\}$. The higher order amplitudes and harmonics,  $A_{j,1}$, $A_{j,2}$, $R_{j,1}$ $B_{0,m}$ etc.~can all be written in terms of the 0$^{th}$ order amplitudes $A_{j,0}$; therefore, we define $A_{j}\equiv A_{j,0}$ to simplify our notation. Finally, as already mentioned above, the small parameter $\varepsilon$ represents the distance from the onset of the instability. Treating the variational coupling as the perturbative variable allows writing $\varepsilon c_\mathrm{v,p} =c_\mathrm{v}-c_\mathrm{v,c}$ where 
$
    c_\mathrm{v,c}=\pm \sqrt{c_\mathrm{n}^2+f_1(k_{\rm{c}})f_2(k_{\rm{c}})}
$ is the critical variational coupling for the onset of instability.

The expansion in \cref{eq:eps_expansion} yields a system of equations that can be solved self-consistently at each order (see Appendix B). More specifically, Fredholm's alternative at order $\mathcal{O}\left(\varepsilon^{3/2}\right)$ yields a solvability condition which results in the amplitude equations having the expected Ginzburg-Landau form for the pattern amplitudes $A_j$ with wave vector $\mathbf{k}_j,j\in \left\{1,2,3,4,5,6\right\}$:
\begin{equation}
          \partial_T A_1 =\bar{\epsilon} A_1  -  D_X \partial_X^2 A_1 -  \left(2 i k \partial_X +\partial_Y^2\right)^2 A_1  +a  A_2^* A_3^* -A_1 \sum_{n=1}^6 c_{1n}\left | A_n \right|^2 
\end{equation}
and 
\begin{equation}
\partial_T A_4 =\bar{\epsilon} A_4  -  D_X \partial_X^2 A_4 -  \left(2 i k \partial_X +\partial_Y^2\right)^2 A_4  +a  A_5^* A_6^* -A_4 \sum_{n=1}^6 c_{4n}\left | A_n \right|^2;    
\end{equation}
the respective companion equations for $A_2, A_3, A_5$ and $A_6$ are obtained by cyclic permutations of the indices $1,2,3$ and $4,5,6$.  The explicit expressions for the coefficients $\bar{\epsilon}$, $a$, $c_{1n}$, $c_{4n}$, and $D_X$ in terms of the uncoupled variables can be found in \cref{sect:AppendixWNA}.  The resulting equations are consistent with those derived in analyses of the uncoupled gSH equation and one-dimensional coupled SH equations \cite{PhysRevE.54.1560, schuler2014spatio, tateyama2026higher}.

\begin{figure}[t!]
\centering
\includegraphics[width=1.0\linewidth]{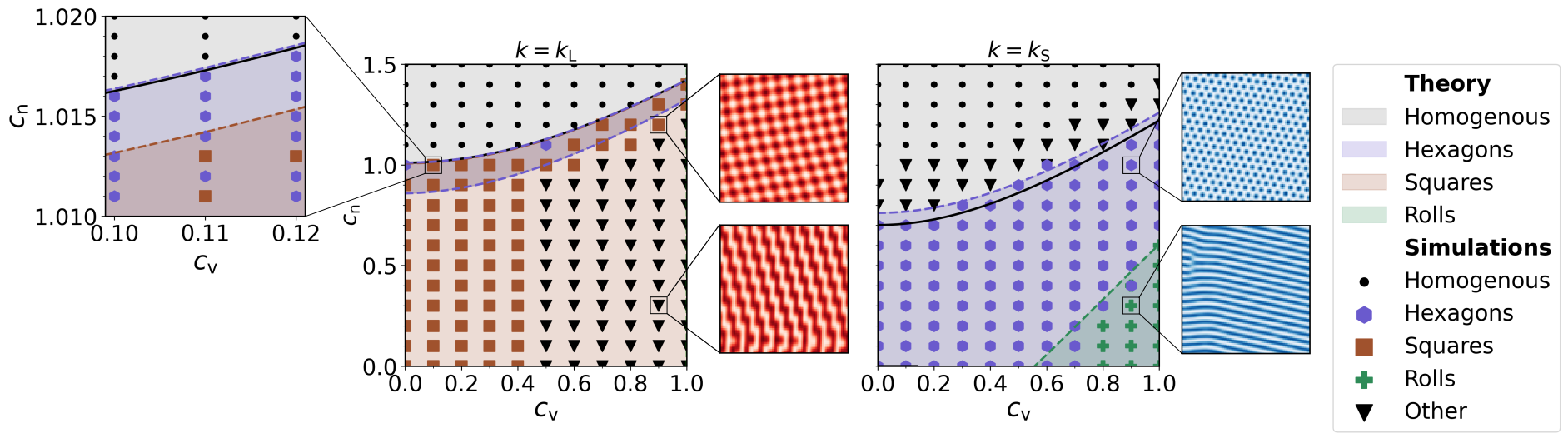}
\caption{\label{fig:fig3}{{Analytical predictions and numerical results for the pattern formation of two coupled gSH equations with characteristic inverse length scales $q_1=1$ and $q_2=1.8$. The left and right panels show  results for the long and the short wavelength instabilities, respectively. The leftmost inset shows the behavior near the marginal stability curve while the other insets show representative patterns. Parameters were set to $\epsilon_1=0.2$, $\alpha_1=0.036$, $\beta_1=-0.28$, $\gamma_1=1$, $\epsilon_2=0.1$, $\alpha_2=0.5$, $\beta_2=1$ and $\gamma_2=0$. }}
}
\end{figure}

The linear stability analysis in Section \ref{sect:linstab} identified regions where we expect true stability for the coupled gSH equations but also regimes where the system does not have a truly stable homogeneous state for $q_2$ sufficiently close to 1. In the latter region, any perturbation is expected to grow and thus the amplitude equation approach is questionable. Hence, we first focus on the case $q_2=1.8$ which is in the region where the system has a true stability threshold and we thus have perturbative control. We note that this parameter region does not feature any oscillatory instabilities and therefore no predicted dynamic patterns. 

For the specific case with $q_2=1.8$, the amplitude equations yield three stationary solutions: (1) roll patterns with $A_1=A_\mathrm{R}$ and $A_i=0$ for $i\neq 1$; (2) squares with $A_1=A_4=A_\mathrm{S}$ and $A_i=0$ for $i\neq 1,4$; and (3) hexagons with $A_1=A_2=A_3 =A_\mathrm{H}$ and $A_i=0$ for $i= 4,5,6$. The wave vectors corresponding to each amplitude satisfies $\left|\mathbf{k}_j \right|=k_c$, $\mathbf{k}_1+\mathbf{k}_2+\mathbf{k}_3=0$, $\mathbf{k}_4+\mathbf{k}_5+\mathbf{k}_6=0$ and $\mathbf{k}_j \cdot \mathbf{k}_{j+3}=0$ for $j=1,2,3$. 
This allows us to choose such parameters that, in the uncoupled limit, the $\psi$ field forms squares and the $\phi$ field forms hexagons. Based on our analysis, this pattern combination can be expected to exhibit the richest set of stable patterns, see \cref{fig:fig6} in the Appendix. Linear stability analysis around each specific pattern solution is performed to determine their stability regions. 

For this chosen length scale separation, there is no oscillatory instability (cf.~\cref{fig:fig2}), only short- and long-wavelength Turing instabilities. The stability regions for each pattern can be expressed by linear combinations of the uncoupled parameters
$
    \alpha'=\alpha_1  \left(c_\mathrm{n}^2-c_\mathrm{v}^2\right)\left(c_\mathrm{n}+c_\mathrm{v}\right)+\alpha_2 f_1^3\left(k_{\rm{c}}\right), 
$    
$
    \beta'= \beta_1\left(c_\mathrm{n}+c_\mathrm{v}\right)^2 \left(c_\mathrm{v}^2-c_\mathrm{n}^2\right) + \beta_2 f_1^4\left(k_{\rm{c}}\right)
$
and
$
    \gamma'= \gamma_1 k_\mathrm{c}^4  \left(c_\mathrm{n}+c_\mathrm{v}\right)^2 \left(c_\mathrm{v}^2-c_\mathrm{n}^2\right) + \gamma_2  k_\mathrm{c}^4 f_1^4\left(k_{\rm{c}}\right). 
$ The long wavelength mode has a stability region for hexagonal patterns determined by
\begin{equation}\label{eq:hex2}
\frac{-\alpha'^2}{15\beta'+56\gamma'}<\bar{\epsilon} < \frac{16\alpha'^2(3\beta'+13\gamma')}{(3\beta'+16\gamma')^2},
\end{equation}
while stable square patterns emerge when $\beta'<0$ and
\begin{equation} \label{eq:sqrs}
    0<\frac{4\alpha'^2(9\beta'+32\gamma')}{(3\beta'+16\gamma')^2}<\bar{\epsilon}.
\end{equation}
Similarly, the short wavelength mode has a hexagonal stability region given by \cref{eq:hex2} and yields stable rolls when $\beta'>0$ and
\begin{equation}
    0<\frac{4 \alpha'^2\left(3\beta'+16\gamma'\right)}{\left(3\beta'+4\gamma'\right)^2}<\bar{\epsilon}.
\end{equation}
These stability regions are in agreement with those identified by Kubstrup \textit{et al.}~for an uncoupled gSH equation~\cite{PhysRevE.54.1560} but expressed in terms of the coupled variables of the present work.

The long wavelength squares and short wavelength hexagons pattern are preferred for the uncoupled equations. This leads them to be the dominant patterns appearing even for the coupled system (\cref{fig:fig3}). However, the weakly non-linear analysis also predicts long wavelength hexagons to be stable close to instability onset and small wavelength rolls being stable far away from the instability onset. Interestingly, the long wavelength square-hexagon and the short wavelength roll-hexagon stability regions overlap which results in bistability in the patterning. 

Next, we focus on the special case $q_2=1=q_1$. As already discussed, the system does not have in this region any true stability and there is always one positive eigenvalue. Hence, we perform the analysis around the zero crossing of the smaller eigenvalue. Consequently, the wavenumber $k=1$ determines approximately the system behavior. The smaller eigenvalue corresponds to the eigenvector along the direction of antisymmetric arrangements of $\phi$ and $\psi$, \textit{i.e.}, out-of-phase patterns, which due to the run-and-chase dynamics induced by the non-reciprocal couplings is expected to correspond to propagating patterns. We expect the analytical approximation thus to provide reasonable predictions for the propagating patterns. However, for static patterns, where the fields are in phase, and are determined by the always positive eigenvalue, the predictive power can be expected to be more limited.

\begin{figure}[t!]
\centering
\includegraphics[width=1\linewidth]{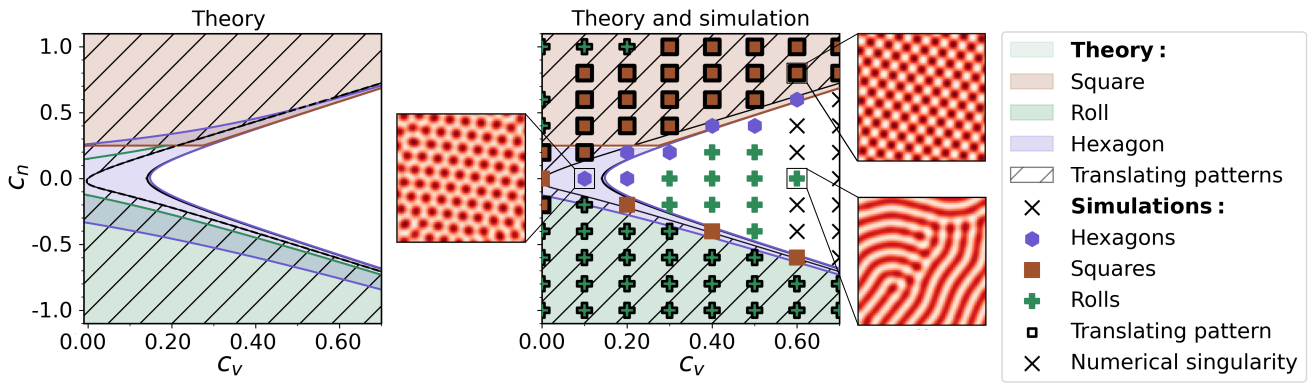}
\caption{\label{fig:fig4}
{
Pattern phase diagram for $q_1=q_2=1$. Shaded regions indicate theoretically predicted stable rolls (green), squares (red), and hexagons (blue). Hatching indicates predicted propagation. Symbols denote patterns observed in simulations: red squares, blue hexagons, and green crosses for rolls. Black crosses indicate simulations that did not converge because of numerical singularities. Insets show representative $\psi$-field configurations. Parameters were set to $\epsilon_1=0.2$, $\alpha_1=0.036$, $\beta_1=-0.28$, $\gamma_1=1$, $\epsilon_2=0.1$, $\alpha_2=0.5$, $\beta_2=1$, and $\gamma_2=0$.  }}
\end{figure}

For the employed parameters in \cref{fig:fig4}, the positive branch of the dispersion relation leads to a stability region for squares given by \cref{eq:sqrs} and hexagons given by \cref{eq:hex2}.

The same analysis around the negative branch of $c_\mathrm{n}$ results in the hexagonal stability having same criteria but square patterning is not stable around this branch. Instead, roll solutions are stable for $c_\mathrm{n}< - \sqrt{c_\mathrm{v}^2-f_1(1)f_2(1)}$. The coupling parameter space is thus expected to be dominated by traveling patterns of rolls or squares and there being only a small region of static hexagons. Additionally, a large part of the parameter space cannot be analyzed by the above approach as its behavior is determined purely by the first positive eigenvalue. For $q_2=1$, this eigenvalue is always positive which makes it not amenable to this type of analysis. As such, we are not able to extract pattern predictions for coupling parameters in the region defined by $c^2_\mathrm{n}<c^2_\mathrm{v}-f_1(1)f_2(1)$ outlined in black in \cref{fig:fig4} and visible as the white region in \cref{fig:fig6}.

For the special case $c_\mathrm{n}=\pm c_\mathrm{v}$, one of the governing equations, \cref{eq:SH_1} and \cref{eq:SH_2} decouple. As a result, along the diagonal $c_\mathrm{n}=c_\mathrm{v}$,  the hexagon forming equation for $\phi$ evolves independently of $\psi$. The $\psi$-field is in turn subjugated to the $\phi$-field resulting in hexagonal pattern formation. Similarly along $c_\mathrm{n}=-c_\mathrm{v}$ the square forming field $\psi$ evolves freely and $\phi$ becomes subjugated, resulting in square pattern formation.

To summarize briefly, we have here derived a set of amplitude equations for two non-variationally coupled gSH equations for the case of a stationary instability. We considered the derived equations in their regime of validity for the case $q_2=1.8$, as well as away from their expected domain of applicability for the case $q_2=1$. In both cases, the observed patterns are determined by the patterns of the uncoupled equations in a large part of the parameter space. However, the couplings are also able to induce bifurcation to new types of patterns.

\subsection{Single mode analysis}\label{sect:SMA}

While the amplitude equation approach has provided important quantitative insights into the pattern formation process, it does not however adequately capture the emergence of more complex pattern dynamics as the analysis was performed around a point featuring only stationary instabilities. Weakly non-linear stability analysis around the CD2 points, as was done in Ref.~\cite{localcontrol}, yields, \textit{e.g.}, predictions for parameter regions of Turing and wave instability coexistence.  However, since our primary interest is in the dynamics at $q_2=1$, and not at the CD2 point, we opt for a different approach, namely that of the single mode approximation (see, \textit{e.g.}, Refs. \cite{you2020nonreciprocity,tateyama2024pattern}). In this approximation,  the dynamics of a single Fourier mode is considered. This allows traveling solutions for out of phase amplitudes \cite{you2020nonreciprocity}.  
The fields can be decomposed into spatial Fourier modes, \textit{i.e},
$
    \mathbf{\Psi}\left(\mathbf{r},t\right)=\sum_{\mathbf{k}} \hat{\mathbf{\Psi}}\left(\mathbf{k},t\right)e^{-i\mathbf{k}\cdot \mathbf{r}}.
$
We focus on the dominant Fourier mode which corresponds to $\left|\mathbf{k}\right|=1$ such that $\mathbf{k\cdot \mathbf{r}}=x$. This yields $\mathbf{\Psi}=\binom{A_1 (t)}{B_1 (t)}e^{ix}$ and reduces the coupled gSH equations, \cref{eq:SH_1,eq:SH_2}, to  
\begin{equation}\label{eq:A1}
    \partial_t A_1 =\epsilon_1 A_1 -g_1  \left| A_1\right|^2A_1+\left(c_\mathrm{v}+c_\mathrm{n}\right)B_1
\end{equation}
and 
\begin{equation}\label{eq:B1}
    \partial_t B_1 =\epsilon_2 B_1 -g_2  \left| B_1\right|^2B_1+\left(c_\mathrm{v}-c_\mathrm{n}\right)A_1
\end{equation}
where $g_1=3\beta_1+16\gamma_1$ and $g_2=3 \beta_2+16 \gamma_2$. Upon expressing the amplitudes as $A_1=a_1 e^{i\theta_1(t)}$ and $B_1=b_1 e^{i\theta_2(t)}$ and defining the phase difference $\Theta(t)=\theta_1(t)-\theta_2(t)$, \cref{eq:A1} and \cref{eq:B1} can be reformulated to express the time evolution of the phase difference as
\begin{equation}\label{eq:theta_eom}
    \partial_t\Theta =-\left(\left(c_\mathrm{v}-c_\mathrm{n}\right)\frac{a_1}{b_1}+\left(c_\mathrm{v}+c_\mathrm{n}\right)\frac{b_1}{a_1}\right)\sin \left(\Theta(t)\right)
\end{equation}

Traveling pattern solutions emerge from the run-and-chase dynamics induced by the non-reciprocal couplings and exist for $\Theta\neq 0$. Steady states for \cref{eq:A1,eq:B1,eq:theta_eom}, \textit{i.e.}, $\partial_t \Theta = \partial_t a_1=\partial_t b_1=0$, imply that the amplitudes have to satisfy
$
\epsilon_1 a_1 -g_1  \left| a_1\right|^2a_1+\left(c_\mathrm{v}+c_\mathrm{n}\right)\cos \left(\Theta\right) b_1=0,
$
$
\epsilon_2 b_1 -g_2  \left| b_1\right|^2b_1+\left(c_\mathrm{v}-c_\mathrm{n}\right) \cos \left(\Theta\right) a_1=0
$
and
$
    \left(\left(c_\mathrm{v}-c_\mathrm{n}\right)\frac{a_1}{b_1}+\left(c_\mathrm{v}+c_\mathrm{n}\right)\frac{b_1}{a_1}\right)=0
$
since $\sin\left(\Theta\right)\neq 0$ in general. This allows finding the explicit solutions
$
    a_1=\sqrt{\frac{\left(\epsilon_1+\epsilon_2\right)\left(c_\mathrm{v}+c_\mathrm{n}\right)}{g_2\left(c_\mathrm{n}-c_\mathrm{v}\right)+g_1\left(c_\mathrm{v}+c_\mathrm{n}\right)}}
$
and
$
    b_1=\sqrt{\frac{\left(\epsilon_1+\epsilon_2\right)\left(c_\mathrm{n}-c_\mathrm{v}\right)}{g_2\left(c_\mathrm{n}-c_\mathrm{v}\right)+g_1\left(c_\mathrm{v}+c_\mathrm{n}\right)}}.
$
Using these amplitudes, we reach the conclusion that the boundary for the existence of a real steady state phase difference, governed by \cref{eq:theta_eom}, is given by
\begin{equation}\label{eq:pithfork}
\begin{split}
     & \left((c_\mathrm{n} -c_\mathrm{v} ) (c_\mathrm{n} +c_\mathrm{v} ) (g_1 (c_\mathrm{n} +c_\mathrm{v} )+g_2 (c_\mathrm{n} -c_\mathrm{v} ))^2 \right.
    \\&\left. - \left(g_1  \epsilon_2 (c_\mathrm{n} +c_\mathrm{v} )+\epsilon_1 g_2 (c_\mathrm{v} -c_\mathrm{n} )\right)\right)^2=0.
\end{split}
\end{equation}

From this, the couplings $c_\mathrm{n}$ or $c_\mathrm{v}$ can be solved. The resulting expressions which predict the onset of propagating patterns are presented in \cref{fig:fig5}.

In the coupled SH model in 1D studied in Ref. \cite{tateyama2024pattern}, both a Hopf and saddle-node bifurcation were identified in addition to a pitchfork bifurcation. The latter is presented in this work as \cref{eq:pithfork}. The two other bifurcations are also observed here in 1D for $c_\mathrm{n}>0$. However, no 2D equivalents of the ``swap'' or ``chiral-swap'' patterns reported in the same work \cite{tateyama2024pattern} are observed here. In Ref.~\cite{tateyama2024pattern}, the authors derived analytical expressions to predict the parameter regions where such bifurcations can be observed, but as these do not appear to play any significant roles in the present 2D-system, we will not pursue them in detail here.

\section{\label{sect:numerics} Numerical analysis}
To verify and extend the predictions of the analytical theory in \cref{sect:wna}, we integrate the coupled gSH equations numerically. Following prior work on gSH systems, we use a semi-implicit Euler scheme together with a pseudo-spectral method for the numerical integration~\cite{PhysRevE.54.1560,EFF}. A system of size $200 \times 200$ discretized on a $256 \times 256$ grid was employed. The initial homogeneous state was perturbed by uniform random noise sampled from the interval $\left[-0.5, 0.5\right]$. The simulations were run until $t_\mathrm{end}=20000$ which visual inspection indicated was sufficient for the initial transients to decay. 

The region covered by our analytical theory was numerically probed using a coupling parameter spacing $\Delta c_\mathrm{n}=\Delta c_\mathrm{v}=0.1$. First, we chose a case, $q_2=1.8$, within the applicability range of the amplitude equation approach such that the analytical prediction may be expected to be in reasonable agreement with the numerical results. In \cref{fig:fig3}, we show that the analytical predictions and the numerical simulations indeed are in good agreement for both long- and short-wavelength patterns. As expected, the dominant patterns are those of the uncoupled equations, namely for long-wavelength squares and for short-wavelength hexagons. However, as predicted by theory, we also observe long-wavelength hexagons close to the instability onset and short wavelength rolls far away from onset.  A small region of hexagon-square bistability also exists, in agreement with our theory. As shown in \cref{fig:fig3}, the square-hexagon bistability region does not transition smoothly from hexagons to squares, suggesting that the preferred pattern is determined by the initial conditions and time-evolution. Away from the instability onset, for $c_\mathrm{v}\geq0.5$, the long-wavelength instability features spatially complex patterns that cannot be assigned as either squares, rolls, or hexagons. This assigning challenge arises from the strong non-linear effects that are enhanced by the coupling of the long wavelength patterned field with the short wavelength patterned field, and as such not quantitatively captured by the weakly non-linear analysis.

In contrast to the  $q_2=1.8$ case, where the amplitude equation formalism can be expected to hold, we next focus on the special case of $q_2=1=q_1$. As discussed already in \cref{sect:wna}, this special case has no true instability onset, and hence the amplitude equation formalism is outside its domain of applicability in this case. Nevertheless, the numerical results in \cref{fig:fig4} show broad general agreement with our analytical predictions. The dominant patterns are traveling squares, traveling rolls, and static hexagons. The hexagons appear close to the marginal stability curve of the second eigenvalue, along the diagonal $c_\mathrm{v}=c_\mathrm{n}$, as expected. The always positive eigenvalue region corresponds to formation of labyrinthine roll patterns, as predicted by perturbing in $\epsilon_1$ and $\epsilon_2$. With larger values of the coupling, $c_\mathrm{v}>0.5$ the simulations no longer converge due to numerical singularities resulting from the linear terms not being able to balance the non-linear terms as the latter become dominant.

Comparing the response at $q_1=q_2=1$ with the $q_1=1; q_2=1.8$ parameter pair shows clear difference in the relative agreement between theory and simulation. The analytical predictions for $q_2=1.8$ agree closely with simulations and cover the full parameter space, predicting the onset of the different patterns with reasonable accuracy. The $q_2=1$ case, however, only shows qualitative agreement with simulations. It predicts at general level the parameter regions where a certain pattern rises but at a quantitative level, the stability region predictions do not agree with simulations. Overall, the data comparison in \cref{fig:fig4} shows that two types of patterns (stationary and traveling) dominate the system behavior. 

\begin{figure}[t!]
\centering
\includegraphics[width=1\linewidth]{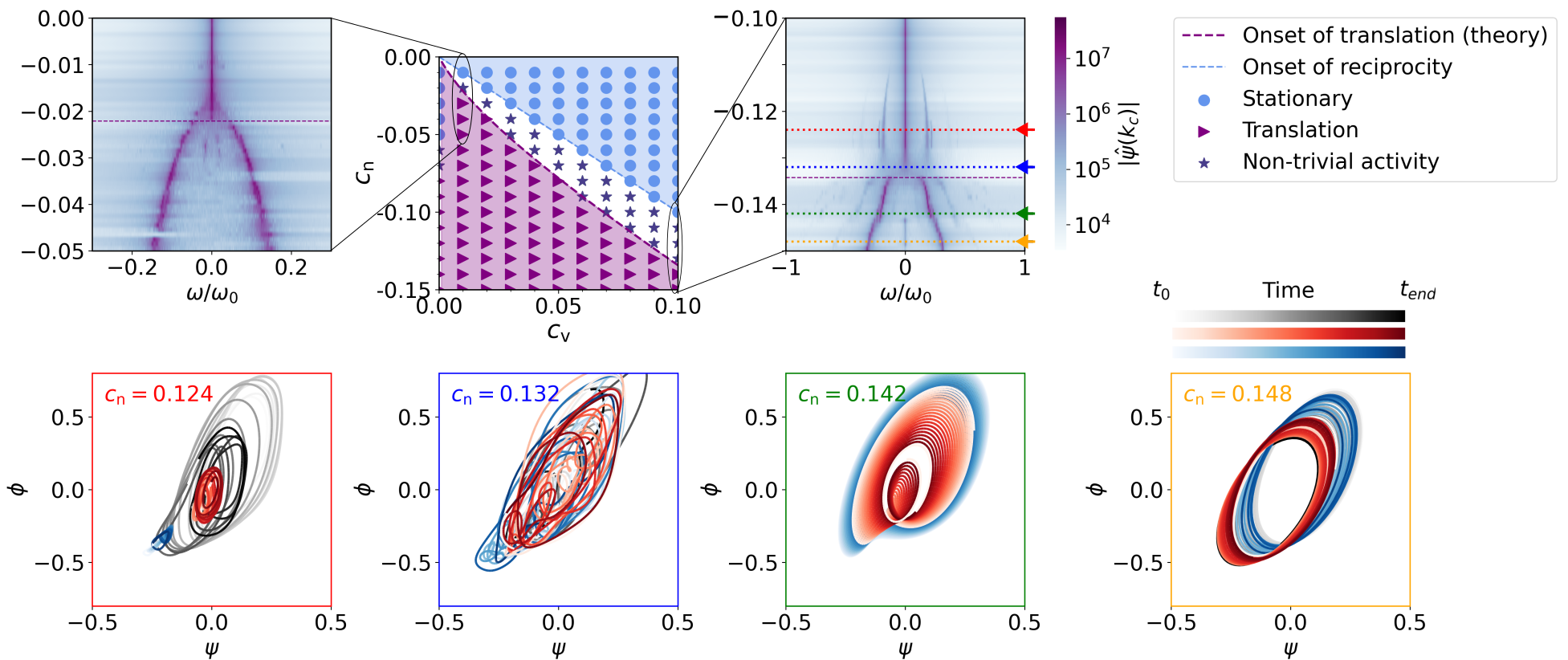}
\caption{\label{fig:fig5}  
{
Pattern dynamics as a function of the coupling parameters. Top  center: Analytical predictions for the onset of translating patterns (purple dashed line), reciprocity (blue dashed line) and corresponding simulation results (symbols). Top left and right: the Fourier amplitude $\left | \hat{\psi}\left(\omega,\mathbf{k}_c\right) \right |$ of the dominant spatial mode as a function of $c_n$ and the normalized frequency $\omega/\omega_0$, for $c_v=0.01$ and $c_v=0.1$, respectively. Here $\omega_0$ is the maximum resolvable frequency. 
Bottom: Trajectories in the $\psi\phi$-plane  for selected  $c_\mathrm{n}$ values. Red, blue and black color gradients show the time evolution at three randomly selected spatial points. The selected $c_\mathrm{n}$ values are marked by the horizontal colored lines in the top-right panel, with colors matching the trajectory panel frames.}}
\end{figure}

To analyze the response further, we follow the approach of Ref. \cite{tateyama2024pattern} for extracting the different dynamic states of two coupled SH equations via the Fourier power-spectrum of the $\psi$-field. While Ref.~\cite{tateyama2024pattern} demonstrated the approach in 1D, we here extend the use to the analysis of our 2D system. In contrast to 1D, where mapping out the entire parameter space to achieve understanding of the complete spatio-temporal pattern identity was feasible~\cite{tateyama2024pattern}, for our 2D system, the computational cost becomes prohibitive for such an extensive scan of the parameter space. Instead, we select two parameter slices corresponding to different patterning regions, $c_\mathrm{v}=0.01$ and $c_\mathrm{v}=0.1$ (\cref{fig:fig5}). 
We expand $\psi$ in a Fourier series
\begin{equation}
    \psi\left(\mathbf{r},t\right)=\sum_{\omega,\mathbf{k}} \hat{\psi}\left(\omega,\mathbf{k}\right)e^{-i\left(\mathbf{k}\cdot \mathbf{r}-\omega t\right)}
\end{equation}
where $\omega$ is the frequency and $\mathbf{k}$ the wave vector. Following Ref.~\cite{tateyama2024pattern}, we focus on the $\omega$-dependency of the Fourier coefficient for the dominant spatial mode $ \hat{\psi}\left(\omega,\mathbf{k}=\mathbf{k}_c\right)$.

Stationary patterns $ \hat{\psi}\left(\omega,\mathbf{k}=\mathbf{k}_c\right) $ result in a peak at $\omega=0$ while traveling patterns register as peak(s) at $\omega\neq 0$. If the $ \hat{\psi}\left(\omega,\mathbf{k}=\mathbf{k}_c\right) $ response differs from these two simple cases, we consider the system to have ``non-trivial dynamics''. Indications of several different types of non-trivial dynamics emerge in the analysis but no rigorous classification beyond the finer detail analysis of the transition region from stationary to traveling patterns is pursued in the present work. 

The analytical prediction, \cref{eq:pithfork}, for the onset of translational motion superposed with the direct numerical simulations results along with the dominant Fourier amplitude calculated as a function of $c_\mathrm{n}$ for two different $c_\mathrm{v}$ values and representative time evolution visualizations of the pattern dynamics can be found in \cref{fig:fig5}. The dominant Fourier amplitude as a function of $c_\mathrm{n}$ is shown for both $c_\mathrm{v}=0.01$ and $c_\mathrm{v}=0.1$.  The $c_\mathrm{v}=0.01$ case results in two distinct types of dynamics, namely static and translating patterns. The analytical prediction and the numerical simulations show excellent agreement between the two approaches for the onset of translational motion.

Considering the comparison of analytical onset prediction and numerical results, it is worth noting that the analysis for the onset of translational motion is not valid for $c_\mathrm{v}= 0$. However, the onset of dynamic patterns obtained in the numerical simulations here is in close agreement with the linear stability analysis in \cref{sect:linstab}, specifically the onset of oscillatory instability.

 Prior to the onset of translational motion, the peak at $\omega=0$ broadens indicating the emergence of active patterns. This broadening occurs in the parameter region between the reciprocity, $c_\mathrm{n}=c_\mathrm{v}$, and the translational motion onsets, \cref{eq:pithfork}. Visual inspection reveals that in this parameter region, the $\psi$- and $\phi$-fields form square and hexagonal patterns respectively that undergo persistent, irregular time-evolution. This response features merging and splitting of the peaks. This behavior closely resembles the ``active Rosensweig'' patterns previously observed in both simulations and experiments \cite{EFF}. The merging and splitting of peaks also bears semblance to the ``sources'' and ``sinks'' reported for two non-variationally coupled SH equations in Ref. \cite{tateyama2024pattern}. These types of source and sink defects are a generic feature of dynamic systems featuring oscillatory instabilities \cite{van1999sources,gelens2011traveling}.

Notably, the irregular activity featuring merging and splitting of peaks vanishes when decreasing the system size (in numerical simulations). Similarly, the sources and sinks were not seen for smaller system sizes in Ref. \cite{tateyama2024pattern}. The observed irregular dynamics therefore more likely arise from long wavelength mode interactions or defect dynamics rather than representing a novel system state, such as identified in Refs. \cite{tateyama2024pattern,tateyama2026higher}. The irregular temporal dynamics become stronger with increasing coupling strength between the two fields $\phi$ and $\psi$. This is visible in \cref{fig:fig5} as enhanced $\hat{\psi}(\mathbf{k}_\mathrm{c})$ peak broadening at higher values of $c_\mathrm{v}$ [see also Supplemental Material (SM) Movies 1, 2 and 3]. This observation is also consistent with the fact that near the diagonals, \textit{i.e} $c_\mathrm{n} \approx c_\mathrm{v}$, the phase velocity is expected to scale as $ \sim \sqrt{c_\mathrm{v}}$ based on \cref{eq:theta_eom}.

The dominant Fourier amplitude for $c_\mathrm{v}=0.1$ in \cref{fig:fig5} reveals a richer set of pattern dynamics compared to the case of $c_\mathrm{v}=0.01$. To analyze the dynamics, the time evolution of the system at three representative points is shown in the $\psi\phi$-plane, similar to what was done in Ref. \cite{saha2020scalar}. The time evolution plots correspond to numerical simulation time after the initial transient dynamics have vanished. 
Perusal of the Fourier amplitude reveals that following the onset of non-reciprocity, \textit{i.e.}, for $c_\mathrm{n}<-0.1$, a distinct peak at $\omega=0$, as well as two minor -- but distinct -- peaks at $\omega\neq 0$ emerge. Such a dominant Fourier amplitude corresponds to static patterns (peak at $\omega=0$) that have localized regions of activity (minor peaks at $\omega\neq 0$). The localized regions of activity typically occur at, \textit{e.g.}, grain boundaries where the patterns face each other out of phase (SM Movie 4). Also the bottom row of plots in \cref{fig:fig5} time evolution plots demonstrates this: the time trajectory depends strongly on the chosen sample point, which indicates coexistence between regions of high and low amplitude oscillations. 

Decreasing the non-variational coupling $c_\mathrm{n}$ further broadens the peak corresponding to $\omega=0$. This is similar to the peak broadening taking place at $c_\mathrm{v}=0.01$ just before the onset of translational motion. The simulations reveal that the broadening results from the density peaks of the patterns undergoing constant irregular motion. In the $\psi\phi$-plane, such dynamics manifest themselves as chaotic appearing trajectories (\cref{fig:fig5}). Notably, in this parameter region, the rate of pattern dynamics is much higher than seen at $c_\mathrm{v}=0.01$. Additionally, the pattern does not feature an overall square geometry and large scale collective translation of the peaks is not observed at this increased non-variational coupling region. Intermediate values of $c_\mathrm{v}=0.05$ features similar irregular pattern dynamics with no long ranged collective translation of peaks while preserving the overall square geometry. SM Movies 1, 2, and 3 visualize these pattern dynamics. 

Preliminary analysis of the system's Lyapunov spectrum seems to suggest that these irregularly evolving patterns are in fact chaotic. However, we leave a more comprehensive analysis of the  Lyapunov spectra for potential future work.

Further increase of the magnitude of the non-variational coupling leads to translating patterns emerging in the dominant Fourier amplitude. Namely, this is shown by the two well defined peaks at $\omega\neq0$ at non-variational coupling values that agree well with the analytical prediction for the onset of translating patterns. However, unlike the $c_\mathrm{v}=0.01$ case, the first appearance of propagating patterns involves also additional secondary long wavelength oscillations in the pattern (SM Movie 5). These secondary oscillations are visible in \cref{fig:fig5} as the periodic deviations from an elliptical orbit in the $\psi\phi$-plane trajectory. 

Finally, the dominant Fourier amplitude analysis shows that the onset of translational motion is followed by a secondary transition. This is visible in the Fourier spectrum as a sudden change in the peaks evolution as a function of the coupling. In the simulations, this transition shows as propagating patterns with secondary long wavelength oscillations changing into patterns with purely translational propagation (SM Movie 6). Figure \ref{fig:fig5} shows that in this parameter range, the patterning settles into a periodic elliptical orbit in the $\phi\psi$-plane indicating a translating run-and chase pattern. 

It should be noted that a discussion of the patterning by the Fourier spectrum branches above covers only a fraction of the types of dynamics observed in the numerical simulations, as variation of initial conditions and values of the variational coupling $c_\mathrm{v}$ give rise to several other types of dynamics. A more extensive classification of the different types of pattern dynamics and their interplay, however, is left for future work.

\section{Discussion} \label{sect:disc}
In this manuscript, we have reported on the dynamics and pattern formation of two non-variationally coupled gSH equations, each favoring a different pattern. We utilized linear stability analysis, weakly non-linear analysis and numerical simulations to probe the onset behavior and pattern selection. Both characteristic pattern length scales of the two fields and their reciprocal and non-reciprocal coupling strength were allowed to vary, while the rest of the parameters were kept fixed. Linear stability analysis, \cref{fig:fig2}, revealed both static Turing and oscillatory wave instabilities, as well as their codimension-2 points where the onset of both Turing and wave instabilities coincide. The approaches and findings are consistent with previous studies of coupled SH equations, here extended to incorporate the inverse length scales, $q_1$ and $q_2$, as variables \cite{localcontrol,schuler2014spatio, tateyama2024pattern,tateyama2026higher}. Specifically, for fixed values of the control parameters of the two fields, $\epsilon_1$ and $\epsilon_2$, a wave instability is only possible when the preferred length scales are sufficiently close such that only static patterning is observed for disparate preferred length scales. Furthermore, as expected, a wave instability implies that the parameter set does not lead to a stable homogeneous solution for fixed values of $\epsilon_1$ and $\epsilon_2$. 

We also briefly consider the linear stability of non-variationally coupled gSH and Cahn-Hilliard (CH) equations. Similar coupled CH-SH systems have also been studied in, \textit{e.g.}, Ref.~\cite{frohoff2023stationary}, and as such we will not cover it in detail here. At the linear stability level, this system has many of the properties found for the coupled gSH one. The properties shared by the two equation sets include (pattern) length scale separation tendency, that is, emergence of Turing instabilities at two different length scales. Also wave instabilities, as well as a Turing-wave coexistence region emerged for the gSH-CH coupled system. However, differences in the gSH-CH system to the gSH-gSH system can be expected at the non-linear level because the coarsening property of the CH equations patterning can be expected to persist also in the coupled gSH-CH system despite the similarities to the gSH-gSH system at linear stability level. Pattern coarsening can be expected to result in significant differences in the final length scales and patterns between the gSH-gSH and gSH-CH systems. As such it is possible that while at the linear stability level, the CH-gSH and gSH-gSH systems behave qualitatively similarly, the 2D pattern dynamics that emerge can differ significantly. We leave the detailed study of pattern formation phenomena in the gSH-CH system as potential future work. 

For the gSH-gSH system, weakly non-linear analysis yielded predictions for pattern selection. Specifically, the derived amplitude equations incorporated the basic patterns of rolls, squares, and hexagons. The case of $q_1=1; q_2=1.8$ has a stable homogeneous solution. Therefore, perturbative analysis was expected to be reliable: the amplitude equations predict that large regions of the coupling parameter space are dominated by the patterns of the uncoupled equations, namely large squares and small hexagons, but also other patterns, such large hexagons and small rolls. These observations can be rationalized by way of the linear couplings acting as source terms at sufficient separations of the characteristic length scales. Numerical simulations were in quantitative agreement with the analytical predictions.  

For the case $q_1=q_2=1$, the homogeneous solution is never stable. A finite set of growing modes always exists, making perturbative analysis uncontrolled and thus unreliable. Nonetheless, amplitude equations were employed to probe pattern selection even in this regime. Since the eigenvalue used in the weakly non-linear stability analysis corresponds to out of phase solutions, the weakly non-linear analytical theory approach and numerical simulations, summarized in \cref{fig:fig4}, still show qualitative agreement for the propagating patterns. In the parameter region not captured by the weakly non-linear analysis we primarily see the formation of static stripe patterns, in agreement with weakly non-linear stability analysis done in terms of the driving parameters $\epsilon_1, \epsilon_2$ which predicts hexagon-roll bistability in this parameter region.

As a complete 2D scan of the coupling parameter space is computationally costly, we focused on a fine-detailed scan for small values of the coupling parameters to resolve the regions of persistent irregular pattern dynamics. Square-hexagon competition led to similar persistent time evolution as the square-roll competition studied in previous work~\cite{EFF}. Previously, only one set of parameters yielding the persistent irregular activity was identified, whereas here a continuous range of coupling parameter values all yielding qualitatively similar behavior, as well as both square-hexagon and square-roll competition regions, were identified. Furthermore, the persistent irregular dynamics appears in the parameter region between the onsets of non-reciprocity and translational motion predicted by the weakly non-linear analysis. 

As noted above, we observed non-trivial, persistent patterns always in the region between the static and fully translational patterns. In their study of two non-variationally coupled SH equations in 1D, Tateyama \textit{et al.} found a similar region which they called ``Swap'' and ``Chiral Swap'' patterns \cite{tateyama2024pattern, tateyama2026higher}. These patterns emerged between the ``Aligned'' and ``Chiral'' phases which are the 1D equivalents of our static and traveling patterns \cite{tateyama2024pattern}. They also analytically predicted the parameter regions of the respective phases. However, while our system contains the same phases in 1D, when extended to 2D we do not find any direct 2D analogs of the ``swap'' and ``chiral-swap'' patterns, rather in the same parameter ranges we find a collection of complex spatio-temporal dynamics that are not easily classifiable. 

In the present work, the persistent irregular dynamics emerged as a consequence of a square-hexagon competition, while in Ref. \cite{EFF}, a square-roll competition caused it. For completeness, we also examined a square-square competition, which turned out to produce similar persistent, irregular motion. The observed irregular activity thus appears to be a common feature of any two weakly non-reciprocally coupled gSH equations. Additionally, we also observed a series of different active behaviors that cannot be identified as simply translating patterns. They include patterns featuring both static and active regions, non-propagating but laterally oscillating patterns (SM Movie 7), 
patterns undergoing snake-like propagation (SM Movie 8), and patterns featuring long-lived transient propagating patterns that eventually reach a static pattern via nucleation (SM Movie 9). Overall, our observations support an intuitive conclusion that the set of possible spatio-temporal dynamics in 2D is much richer than in 1D. 

We also briefly considered the inclusion of non-adiabatic corrections to our amplitude equations to account for defect motion and pinning following Refs. \cite{PhysRevE.54.1560, boyer2001grain}. While our system appears to be amenable to this type of analysis, we did not identify immediate applications of the approach in terms of the results discussed above. The detailed study of non-adiabatic corrections and their effects on pattern dynamics is thus left for future work.

\section{Conclusions} \label{sect:concl}
We studied here the spatio-temporal dynamics, pattern formation and possible pattern competition of two non-variationally coupled gSH equations utilizing both analytical and numerical methods. We derived the corresponding amplitude equations and employed them to predict the stability of different static patterns including rolls, hexagons, and squares. For patterns of different length scales, where the analytical predictions are expected to hold, our analytical predictions were in excellent agreement with direct numerical simulations. 

For certain ranges of length scales, the system is always unstable due to the constant driving employed in this study. As no true instability onset exists, the standard weakly non-linear analysis has limited predictive power. Nonetheless, weakly non-linear analysis at the onset of instability for the second eigenvalue yields qualitative agreement with direct numerical simulations in terms of pattern selection. This agreement between theory and simulation arises from the second eigenvalue corresponding to out-of-phase solutions. They manifest as traveling patterns which makes them a distinct state from the stationary patterns. More precisely, propagation requires a phase lag distinct from in-phase and anti-phase alignment. Furthermore, by decomposing the order parameter into Fourier modes and studying the dynamics of the dominant Fourier mode, we derived a criterion for the onset of motion for translating patterns. It was shown that the analytical onset prediction was in excellent agreement with corresponding numerical simulations. 

In addition to the static and traveling patterns that were predicted by analytical theory approaches, our numerical simulations also revealed the existence of patterns with more complex dynamics. Perhaps most interestingly, these included patterns with persistent irregular dynamics, akin to what has recently been observed in experimental ferrofluid systems. The irregular motion features merging and splitting of peaks, reminiscent of the ``sources'' and ``sinks'' observed in 1D by Tateyama \textit{et al.} \cite{tateyama2024pattern}. The findings here generalize the observations of Ref.~\cite{EFF} where such activity was observed at only a single choice of coupling parameters $c_\mathrm{n}$ and $c_\mathrm{v}$; more specifically, a continuous range of parameters leading to irregular pattern dynamics was reported instead. Furthermore, our findings reveal a rich set of other complex spatio-temporal dynamics existing in the intermediate regions between static and propagating patterns driven by the non-reciprocal couplings. We also observed similar type of pattern activity for several types of competing pattern geometries. This indicates that the pattern activity and irregularity could be a generic feature of any non-reciprocally coupled systems in two spatial dimensions. 

In conclusion, we have employed analytical and numerical methods to investigate instabilities and pattern dynamics in a coupled gSH equation system in 2D. Our findings reveal that, in addition to simple propagating patterns, the system gives rise to several types of complex pattern dynamics. The observed pattern dynamics appear to be a generic feature of a coupled gSH type system and can therefore potentially be experimentally realized in complex fluid systems featuring competing instabilities similar to electroferrofluid system that initially motivated this model \cite{EFF}.

\section{Acknowledgment}
This work has been supported by the Research Council of Finland through its Centres of Excellence Programme (2022-2029, LIBER) under project number 364205 (M.S.), Novo Nordisk Foundation under project no. NNF22OC0074060 (M.S.), the Vilho, Yrjö and Kalle Väisälä Foundation of the Finnish Academy of Science and Letters (E.S.), and the U.S. National Science Foundation Materials Research Science and Engineering Center at Princeton (DMR-2614599) (M. P. Haataja). Computational resources by CSC IT Centre for Finland and RAMI -- RawMatters Finland Infrastructure are gratefully acknowledged. We also acknowledge CSC for awarding this project access to the LUMI supercomputer, owned by the EuroHPC Joint Undertaking, hosted by CSC (Finland) and the LUMI consortium through a CSC project call. The authors acknowledge persistent, very useful discussions on the physics of irregular patterns and their time evolution with Dr.~Carlo Rigoni and Prof.~Jaakko Timonen.

\section{Author contributions}
E.S. designed and performed the theoretical calculations and numerical simulations. E.S. analyzed the data and performed the results visualization under guidance from the other authors. M.P.Holl participated in the instruction and guidance of E.S. and contributed to the technical numerical solutions. M.S. and M.P.Haataja supervised and conceptualized the research. All authors contributed to writing.
\section{Data availability statement}
Data related to the manuscript plots and an example of an input script file for the simulations will be provided at fairdata.fi. If using the inputs or the open data, we request acknowledging the authors by a citation to the original source (this paper).

\section{Declaration of generative AI and AI-assisted technologies in the manuscript preparation process}

During the preparation of this work, the authors used Aalto AI Assistant for proofreading. After using this service, the authors reviewed and edited the content as needed and take full responsibility for the content of the published article.

\appendix
\section{Linear stability analysis}\label{sect:AppendixLinStab}
Here, the linear stability analysis of two non-variationally coupled gSH equations, \cref{eq:SH_1,eq:SH_2}, is carried out. The gSH equations have a trivial stationary solution 
\begin{equation}
  \boldsymbol{\Psi}=\binom{\psi}{\phi}=\binom{0}{0} \equiv \bar{\boldsymbol{\Psi}}
\end{equation}
and we perform linear stability analysis around this solution. First, a small perturbation $\boldsymbol{\Psi}=\bar{\boldsymbol{\Psi}}+\boldsymbol{\Psi}'$ where
\begin{equation}
  \boldsymbol{\Psi}'=\binom{\psi'}{\phi'}e^{i\mathbf{k}\cdot \mathbf{r}+\omega t}
\end{equation}
is introduced. Here $\mathbf{k}$ is the wavevector and its modulus $ \left | \mathbf{
k}\right | =k $, $\mathbf{r}$ is the position vector, and $\omega$ the angular frequency. 

Next, \cref{eq:SH_1,eq:SH_2} are linearized using this ansatz. This yields the eigenvalue problem 
\begin{equation}
    \omega \binom{\psi'}{\phi'}= \underbrace{\begin{pmatrix}
f_1(k) &  c_\mathrm{v}+c_\mathrm{n}  \\
 c_\mathrm{v}-c_\mathrm{n}& f_2(k) \\ 
\end{pmatrix}}_{L_0} \binom{\psi'}{\phi'}
\end{equation}
where $f_i\equiv \epsilon_i-(q_i^2-k^2)^2$ for $i \in \left\{ 1,2\right\}$. We let $q_1=1$ and leave $q_2$ as a free parameter. Solving for the eigenvalues yields the dispersion relations
\begin{equation}\label{eq:disp_rel2}
    \omega_\pm\left(k\right)=\frac{f_1(k)+f_2(k)}{2}\pm \sqrt{\left(\frac{f_1(k)-f_2(k)}{2}\right)^2-  \left(c_\mathrm{n}^2-c_\mathrm{v}^2\right)}.
\end{equation}

The argument of the square root term in \cref{eq:disp_rel2} determines whether the instability is static or oscillatory. For any $k$, the criteria for oscillatory instabilities is therefore 
\begin{equation}
    c_\mathrm{n}^2-c_\mathrm{v}^2> \left(\frac{f_1(k)-f_2(k)}{2}\right)^2.
\end{equation}
The onset of instability for a dispersion relation with a non-zero imaginary part is determined purely by the real part of \cref{eq:disp_rel}. Letting $\partial_k \mathrm{Re(\omega(k))}=0$ and $\mathrm{Re(\omega(k))}=0$, the criteria for the onset of the oscillatory wave (W) instability are  
\begin{equation}
    k_\mathrm{W}=\sqrt{\frac{1+q_2^2}{2}}
\end{equation}
\begin{equation}\label{eq:epsw}
    q_\mathrm{2,W}=\sqrt{1\pm\sqrt{2\left(\epsilon_{2}+\epsilon_1\right)}}.
\end{equation}
For $k=k_\mathrm{W}$, the eigenvalues become complex at 
\begin{equation}
    c_\mathrm{n}^2-c_{ v}^2 =\frac{1}{4}\left(\epsilon_1-\epsilon_2\right)^2
\end{equation}
which signifies the onset of oscillatory instability.

The static Turing instability has $\omega(k)$ real. We set $\omega_- (k)=0$ and $\partial_k \omega_- (k)=0$. This leads to
\begin{equation}\label{eq:w1w2}
     \partial_k \mathrm{det} L_0 (k)=\partial_k \left(\omega_+(k) \omega_-(k)\right)= \partial_k \left(f_1(k) f_2(k)\right)=0.
\end{equation}
\cref{eq:w1w2} is cubic in $k^2$. Correspondingly, for $q_2 \neq 1$, it has three roots which have one long, one intermediate, and one short wavelength solution. These solutions are referred to as $k_\mathrm{L}$, $k_\mathrm{I}$ and $k_\mathrm{S}$, respectively. Next, we use these solutions to find the marginal stability line via 
\begin{equation}\label{eq:marg_line}
    c_\mathrm{n}^2-c_\mathrm{v}^2+f_1 \left(k_i \right) f_2 \left(k_i \right)=0,\:\:\: i \in \left\{\mathrm{S,I,L}\right\}.
\end{equation}
The intermediate solution $k_\mathrm{I}$, except for the case of $q_2=1=q_1$, corresponds to a minimum in the dispersion relation and is not therefore a critical wavenumber. For $q_1=q_2=1$, $k_\mathrm{I}=1$ corresponds to a maximum in the dispersion relation and, unlike when $q_1\neq q_2$, $k_\mathrm{L}$ and $k_\mathrm{S}$ are no longer maxima. 

The onset of static and oscillatory instabilities coincide at a codimension-two (CD2) point. The CD2 point is the point at which the two corresponding bifurcation curves intersect. It is given by 
\begin{equation}\label{eq:CD2}
    q_{2,\mathrm{CD2}}=q_{2,\mathrm{O}}=\sqrt{1\pm\sqrt{2\left(\epsilon_{2}+\epsilon_1\right)}}
\end{equation}
and 
\begin{equation}\label{eq:CD2_2}
    c_\mathrm{n}^2-c_\mathrm{v}^2+f_1 \left(k_i\right) f_2 \left(k_i\right) \rvert_{q_2=q_\mathrm{2,CD2}}=0,\:\:\: i \in \left\{\mathrm{S,I,L}\right\}.
\end{equation}
Since both static and oscillatory modes go unstable at the CD2-point, regions of coexistence between static and active patterns can exists in the neighborhood of the CD2-point.

\section{Weakly non-linear analysis}\label{sect:AppendixWNA}

As shown in Section \ref{sect:AppendixLinStab}, the system has both static and oscillatory instabilities. These coincide at codimension-2 points which exist only at certain values of the length scale rate $q_2$ and the drivings $\epsilon_1$ or $\epsilon_2$. Priorly, weakly non-linear analysis was performed at such CD2 point of a system consisting of two non-reciprocally coupled SH equations in 1D in Ref.~\cite{localcontrol}. Their analysis yielded predictions for the stability regions for static and oscillatory instabilities, as well as their coexistence regions. Here, we opt to perform the corresponding analysis away from the CD2-points as theoretical predictions of the patterning is sought after. The standard method of multiple scales to derive the relevant amplitude equations describing the dynamics of roll, hexagon, and square patterns is used, following the approach demonstrated for the uncoupled gSH equation in e.g. Refs. \cite{PhysRevE.54.1560, cross2009pattern}.

We now expand about the bifurcation line found from the linear stability analysis, defined by \cref{eq:marg_line}. To do this, we introduce the small variables $\varepsilon$ and define the perturbed variational coupling as 
$\varepsilon c_\mathrm{v,p} =c_\mathrm{v}-c_\mathrm{v,c}$. 
We also introduce the slow variables
\begin{equation}
    X=\varepsilon^{1/2}x,\: \: \: Y=\varepsilon^{1/4}y,\: \: \: {\rm{and}} \ \ T=\varepsilon t.
\end{equation}
Using the chain rule, we get for the derivatives the replacements
\begin{equation}
    \partial_x \to \partial_x+\varepsilon^{1/2}\partial_X,\: \: \: \partial_y \to \partial_y+\varepsilon^{1/4}\partial_Y,\: \: \: \partial_t \to \partial_t+\varepsilon\partial_T.
\end{equation}
We then expand the fields in terms of $\varepsilon$,
\begin{equation}
    \begin{matrix}
        \psi=\varepsilon^{1/2}\psi_0+\varepsilon\psi_1+\varepsilon^{3/2}\psi_2 \\ \phi=\varepsilon^{1/2}\phi_0+\varepsilon\phi_1+\varepsilon^{3/2}\phi_2.
    \end{matrix}
\end{equation}
This leads to a hierarchy of equations
\begin{equation}
    \mathcal{O}\left(\varepsilon^{1/2}\right): \mathcal{L}_0 \left|\Psi_0  \right>=0
\end{equation}
\begin{equation}
    \mathcal{O}\left(\varepsilon\right): \mathcal{L}_0 \left|\Psi_1  \right>=\mathcal{L}_1 \left|\Psi_0  \right>+\mathcal{N}_1
\end{equation}
\begin{equation}
    \mathcal{O}\left(\varepsilon^{3/2}\right): \mathcal{L}_0 \left|\Psi_2  \right>=\mathcal{L}_2\left|\Psi_1  \right>+\mathcal{N}_2
\end{equation}
where the linear operators are defined as
\begin{equation}
\mathcal{L}_0=
\begin{pmatrix}
f_1(k) &  c_\mathrm{v}+c_\mathrm{n}  \\
 c_\mathrm{v}-c_\mathrm{n}& f_2(k) \\ 
\end{pmatrix}
\end{equation}
and
\begin{equation}
    \mathcal{L}_1=\mathcal{L}_2=\begin{pmatrix}
        2\left ( 2\partial_x\partial_X+\partial_Y^2  \right )\left (\partial^2_x+q_1^2  \right ) &0\\ 0& 2\left ( 2\partial_x\partial_X+\partial_Y^2  \right )\left (\partial^2_x+q_2^2  \right )
    \end{pmatrix}.
\end{equation}

To leading order, this reverts to the linear problem, \textit{i.e.},
\begin{equation}
\mathcal{L}_0 \left|\Psi_0  \right>=    \begin{pmatrix}
f_1(k) &  c_\mathrm{v}+c_\mathrm{n}  \\
 c_\mathrm{v}-c_\mathrm{n}& f_2(k) \\ 
\end{pmatrix}\left|\Psi_0  \right>
\end{equation}

The linear problem is solved by 
\begin{equation}
    \left|\Psi_0  \right>=\begin{pmatrix}
        \psi_0 \\ \phi_0
    \end{pmatrix} A_0 e^{i \mathbf{k}_{c} \cdot \mathbf{r}} 
\end{equation}
where the critical wave vector $\mathbf{k_c}$ satisfies $\left|\mathbf{k_c} \right|=1$ where the convenient normalization for our eigenvectors
\begin{equation}
    \begin{pmatrix}
        \psi_0 \\ \phi_0
    \end{pmatrix}=\begin{pmatrix}
        -c_\mathrm{n,c}-c_\mathrm{v,c}  \\f_1\left(k_{\rm{c}}\right)
    \end{pmatrix}
\end{equation}
is used.
We have here defined the inner product as 
\begin{equation}
     \left< \mathbf{u} |  \mathbf{v}  \right>=\int dx dy  \left(\mathbf{u}^\dagger \cdot \mathbf{v} \right)
\end{equation}
where $\cdot$ refers to the standard dot product. This inner-product leads to the linear operator having the adjoint
\begin{equation}
\mathcal{L}^\dagger_0=    \begin{pmatrix}
f_1(k) & c_\mathrm{v}-c_\mathrm{n}   \\
 c_\mathrm{v}+c_\mathrm{n} & f_2(k) \\ 
\end{pmatrix}
\end{equation}

which has the adjoint eigenvectors
\begin{equation}
    \begin{pmatrix}
        \psi_0 \\ \phi_0
    \end{pmatrix}^T=\begin{pmatrix}
        c_\mathrm{n,c}-c_\mathrm{v,c}  \\f_1\left(k_{\rm{c}}\right)
    \end{pmatrix}^T.
\end{equation}
Note here that the adjoints do not feature any complex conjugates because we have chosen our parameters such that all relevant quantities are real. 

The higher (than linear) order equations result in a non-trivial right hand side with linear and non-linear contributions. At $\mathcal{O}\left(\varepsilon\right)$ the equation is solved trivially under the condition that the coefficient of the quadratic term satisfies $\alpha_i\sim\mathcal{O}\left(\varepsilon^{1/2}\right)$ for $i=1,2$. 
In 2D, this assumption is needed to ensure a consistent perturbative expansion in $\varepsilon$.

At $\mathcal{O}\left(\varepsilon^{3/2}\right)$, keeping only terms proportional to $e^{i k x}$, the equation has the form
\begin{equation}
    \mathcal{L}_0 \left | \Psi_2  \right>= \left | G \right>
\end{equation}
where $ \left | G \right>$ is a function of the lower order solutions. We apply the solvability condition
\begin{equation}
     \left< \Psi_0 |  G  \right>=0
\end{equation}
which results in the following amplitude equation
\begin{equation}
          \partial_T A_1 =\bar{\epsilon} A_1  -  D_X \partial_X^2 A_1 -  \left(2 i k \partial_X +\partial_Y^2\right)^2 A_1  +a  A_2^* A_3^* 
        -A_1 \sum_{n=1}^6 c_{1n}\left | A_n \right|^2 
\end{equation}
with coefficients
\begin{equation}
\left\{
\begin{aligned}
N &= f_1^2(k)-\left(c_\mathrm{n}^2-c_\mathrm{v}^2\right), \\[4pt]
a &= \frac{1}{N}\left(
    2\alpha_1\left(c_\mathrm{n}^2-c_\mathrm{v}^2\right)
    \left(c_\mathrm{n}+c_\mathrm{v}\right)
    +2\alpha_2 f_1^3(k)
    \right), \\[4pt]
D_X &= \frac{1}{2}\partial_k^2\omega(k)+4k^2, \\[4pt]
\bar{\varepsilon} &= -\frac{2c_\mathrm{v,c}f_1(k)}{N}
    \left(c_\mathrm{v}-c_\mathrm{v,c}\right), \\[4pt]
c_{12}=c_{13}=c_{45}=c_{46}
    &= \frac{1}{N}\Bigl(
    (6\beta_1+20  k^4 \gamma_1)
    \left(c_\mathrm{n}+c_\mathrm{v}\right)^2
    \left(c_\mathrm{v}^2-c_\mathrm{n}^2\right) \\
    &\qquad {}+(6\beta_2+20 k^4\gamma_2)f_1^4(k)
    \Bigr), \\[4pt]
c_{11}=c_{44}
    &= \frac{1}{N}\Bigl(
    (3\beta_1+16  k^4 \gamma_1)
    \left(c_\mathrm{n}+c_\mathrm{v}\right)^2
    \left(c_\mathrm{v}^2-c_\mathrm{n}^2\right) \\
    &\qquad {}+(3\beta_2+16  k^4 \gamma_2)f_1^4(k)
    \Bigr), \\[4pt]
c_{15}=c_{16}=c_{42}=c_{43}
    &= \frac{1}{N}\Bigl(
    (6\beta_1+28 k^4 \gamma_1)
    \left(c_\mathrm{n}+c_\mathrm{v}\right)^2
    \left(c_\mathrm{v}^2-c_\mathrm{n}^2\right) \\
    &\qquad {}+(6\beta_2+28  k^4\gamma_2)f_1^4(k)
    \Bigr), \\[4pt]
c_{14}=c_{41}
    &= \frac{1}{N}\Bigl(
    (6\beta_1+16  k^4 \gamma_1)
    \left(c_\mathrm{n}+c_\mathrm{v}\right)^2
    \left(c_\mathrm{v}^2-c_\mathrm{n}^2\right) \\
    &\qquad {}+(6\beta_2+16  k^4 \gamma_2)f_1^4(k)
    \Bigr).
\end{aligned}
\right.
\end{equation}
The governing equations for the rest of the amplitudes are obtained following the same procedure. The above amplitude equations were employed to study the relative stability of patterns, including squares, rolls, and hexagons in \cref{sect:wna}.

\begin{figure}[t!]
\centering
\includegraphics[width=0.9\linewidth]{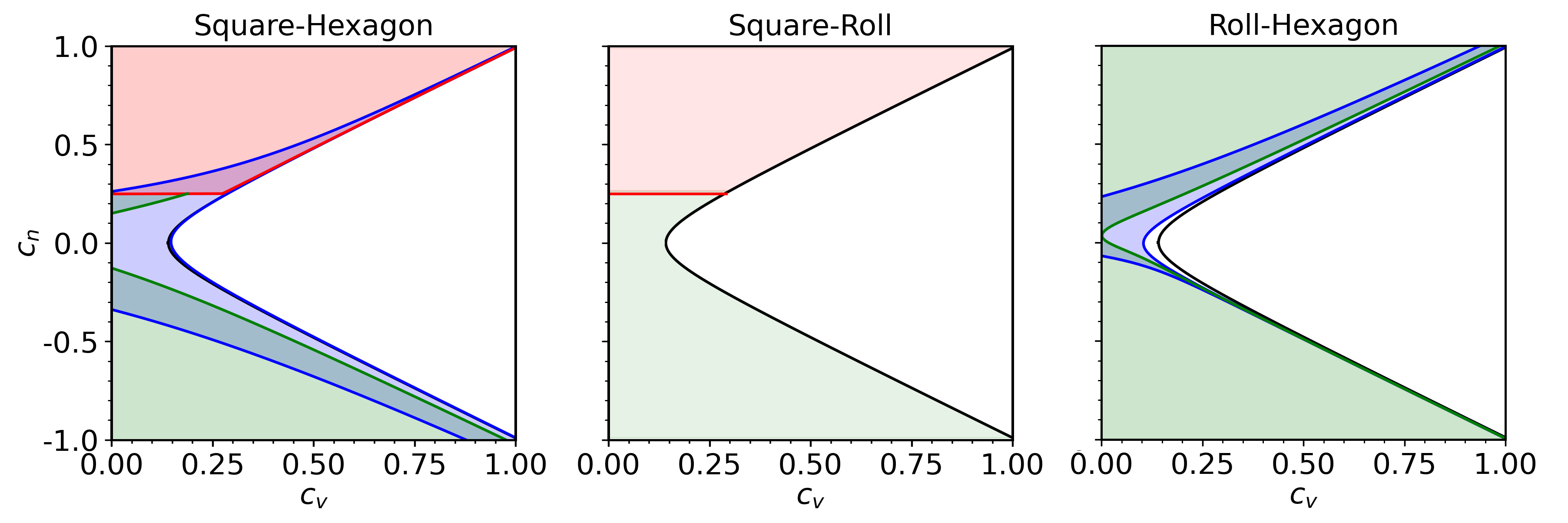}
\caption{\label{fig:fig6} 
Weakly non-linear stability predictions for coupled gSH equations with different preferred pattern geometries. From left to right, the panels show systems whose  uncoupled fields favor  squares and hexagons, squares and rolls, and rolls and  hexagons, respectively. Shaded regions indicate predicted stability of squares (red), hexagon (blue), and rolls (green).}
\end{figure}

\bibliography{references}

\end{document}